\documentclass[11pt,a4paper]{article}
\usepackage[margin=25mm,top=24mm,bottom=25mm,headheight=15pt,headsep=7mm]{geometry}
\usepackage{amsmath,amssymb,amsthm,booktabs,array,fancyhdr}
\usepackage[T1]{fontenc}
\usepackage{lmodern}
\usepackage{microtype}
\usepackage{needspace,placeins}
\allowdisplaybreaks[1]
\newcommand{\Cos}{\mathcal C}
\usepackage[hidelinks,bookmarksnumbered]{hyperref}
\newtheorem{theorem}{Theorem}[section]
\newtheorem{lemma}[theorem]{Lemma}
\newtheorem{prop}[theorem]{Proposition}
\newtheorem{corollary}[theorem]{Corollary}
\theoremstyle{definition}
\newtheorem{example}[theorem]{Example}
\numberwithin{equation}{section}
\newcommand{\F}{\mathbb F}
\newcommand{\Z}{\mathbb Z}
\newcommand{\cB}{\mathcal B}
\newcommand{\cG}{\mathcal G}
\newcommand{\cP}{\mathcal P}
\DeclareMathOperator{\wt}{wt}
\DeclareMathOperator{\Hull}{Hull}
\DeclareMathOperator{\ord}{ord}
\DeclareMathOperator{\lcm}{lcm}
\newcommand{\arx}[1]{\href{https://arxiv.org/abs/#1}{\mbox{arXiv:#1}}}
\hypersetup{pdfauthor={Xun Song},
 pdftitle={Binary Cyclic Codes with Large Minimum-Distance Products at Near-Half Rates},
 pdfkeywords={binary cyclic codes, dual distance, interpolation, cyclotomic cosets}}
\title{\vspace{-1.2cm}\LARGE\bfseries
 Binary Cyclic Codes with Large Minimum-Distance Products at Near-Half Rates}
\author{Xun Song\thanks{Xun Song is with the Hubei Key Laboratory of Applied Mathematics, Faculty of Mathematics and Statistics, Hubei University, Wuhan 430062, China (e-mail: xvnsong@126.com).}}

\date{}
\begin{document}
\begingroup
\makeatletter
\renewcommand{\@fnsymbol}[1]{}
\makeatother
\maketitle
\endgroup
\vspace{-1.6em}
\begin{abstract}
For a binary cyclic $[n,k]$ code, let $d$ and $d^\perp$ denote its
minimum distance and dual distance, respectively. For each $m\ge 32$ and each length $n=2^m\pm 1$, we
construct codes satisfying $dd^\perp/n=\Omega(\sqrt n/(\log_2 n)^2)$.
For $n=2^m-1$, the dimension is $(n-1)/2$. For $n=2^m+1$,
we obtain $|k-(n-1)/2|\le m$ and can take $k=(n-1)/2$ if $4\mid m$. The distance bound follows by interpolation on a rectangular
set of zeros. At length $2^m+1$, a recursive construction gives dimension
$(n-1)/2$ and $\min\{d,d^\perp\}\ge n/(9\cdot 2^{\varphi(m)})$ when $m$
is the product of the first $j\ge 3$ odd primes. Thus both distances
are $n^{1-o(1)}$ as $j\to\infty$. At length $N=2(2^m\pm 1)$, cyclic Plotkin sums give
rate $1/2$ and $dd^\perp/N=\Omega(\sqrt N/(\log_2 N)^2)$. We further analyze a nested family obtained by deleting
cyclotomic cosets and determine the hull dimension for a block
construction at length $2^m-1$.
\end{abstract}


\section{Introduction}\label{sec:introduction}

Let \(C\) be a binary cyclic code of length \(n\) and dimension \(k\).
Write
\[
 d=d(C),\qquad d^\perp=d(C^\perp),\qquad R(C)=\frac{dd^\perp}{n}.
\]
For a given odd length \(n\), how large can \(R(C)\) be if \(k\) is one of the
two integers closest to \(n/2\)? Duality interchanges
these dimensions and preserves \(R(C)\). We therefore seek codes of
dimension \((n-1)/2\).

Zheng, Fang and Qiu~\cite[Section~VI]{ZFQ} asked whether the limit
superior of \(R(C)\) can exceed two when the rate tends to \(1/2\),
and how large it can be. At length \(2^m-1\) with \(m\) odd,
the punctured Reed--Muller code of order \((m-1)/2\) has
\(d=2^{(m+1)/2}-1\) and \(d^\perp=2^{(m+1)/2}\) by the classical
distance formulas~\cite{MS}. Thus \(R(C)\to2\).
For even \(m\), Heng and Hu~\cite{HengHu} gave several constructions
with simultaneous lower bounds on \(d\) and \(d^\perp\).

In an earlier preprint~\cite[Theorem~3.3 and Remark~3.5]{Song}, the
author constructed codes of length \(2^m-1\) with \(k/n\to1/2\) and
\(R(C)\to\infty\), and asked whether the latter limit can be attained
with \(k=(n-1)/2\). Let \(p_1=3,p_2=5,\ldots\) be the odd primes
in increasing order. For \(m=p_1\cdots p_j\), Xu and
Fang~\cite[Remark~4]{XF} obtained \(R(C)=n^{1-o(1)}\) at dimension
\((n+1)/2\) as \(j\to\infty\). Their dual codes give the requested
dimension for this sequence of exponents.

We obtain \(R(C)\to\infty\) at dimension \((n-1)/2\) for
\(n=2^m-1\) as \(m\) runs through all sufficiently large integers.
At length \(2^m+1\), even the existence of a cyclic code of this dimension
depends on \(m\). For instance, no such code exists when \(m\) is an
odd prime power (Lemma~\ref{obstruction}). We give a uniform estimate
for both lengths and a stronger result at length \(2^m+1\) for a
sequence of odd exponents.

\Needspace{9\baselineskip}
\smallskip\noindent\textbf{A bound for both lengths.}\enspace
For \(n=2^m\pm1\), let
\begin{equation}\label{eq:notation}
 s=\lfloor m/2\rfloor,\qquad h=m-s=\lceil m/2\rceil,\qquad H=2^s.
\end{equation}
Suppose that the defining set of \(C\) contains a rectangle with
\(H-1\) columns, \(\ell+1\) rows and steps \(v,qv\), where
\(\gcd(v,n)=1\). For \(q=cH\), \(c\in\{2,4\}\) and
\(1\le\ell\le H/c^2\), the Hartmann--Tzeng bound~\cite{HT} and
Theorem~\ref{grid} give
\[
 d\ge\max\left\{H+\ell,\binom{\lfloor\ell/2\rfloor+2}{2}\right\}.
\]
The second term comes from interpolating at points \((z,z^q)\) with
\(z^n=1\). For \(\ell=\Theta(H/m)\), it exceeds the first term by
a factor of order \(H/m^2\). We prescribe a rectangle of zeros for one
code and an interval of zeros for its dual. The choice of the remaining
cosets gives the dimensions in Theorem~\ref{plus}.

\smallskip\noindent\textbf{Exact dimension at length \(2^m+1\).}\enspace
At length \(2^m-1\) with \(m\) odd, Xu and Fang~\cite[Remark~4]{XF}
select one coset from each pair of opposite nonzero cosets. At length
\(2^m+1\), the congruence \(2^m\equiv-1\pmod n\) implies that every
coset is fixed by negation. We adapt the projection and repetition
steps of Xu and Fang by choosing the dimensions at the leaves of the
recursion independently. For \(m=p_1\cdots p_j\), \(j\ge3\),
Theorem~\ref{rec-main} gives
\[
 k=(n-1)/2,\qquad
 \min\{d,d^\perp\}\ge\frac{n}{9\cdot2^{\varphi(m)}}.
\]
Here \(\varphi\) is Euler's totient function. Since
\(\varphi(m)=o(m)\) along this sequence, \(R(C)=n^{1-o(1)}\).

\smallskip\noindent\textbf{Further constructions.}\enspace
Section~\ref{sec:deletion} revisits the nested codes of~\cite[Section~3.5]{Song}.
If the number \(\ell\) of deleted rows is fixed, then \(R(C)\) is bounded.
If \(\sqrt H=o(\ell)\) and \(m\ell=o(H)\), then \(R(C)\to\infty\).
Section~\ref{sec:plotkin} gives cyclic Plotkin sums of rate exactly
\(1/2\). Section~\ref{sec:blocks} fixes the end bits of each block
to obtain dimension \((n-1)/2\) and determine the hull. Table~\ref{tab:main}
summarizes the bounds.

\begin{table}[!htbp]
\centering\small
\caption{Lower bounds on the normalized distance product \(R(C)\).}
\label{tab:main}
\setlength{\tabcolsep}{2pt}\renewcommand{\arraystretch}{1.22}
\begin{tabular*}{\linewidth}{@{\extracolsep{\fill}}lllll@{}}
\toprule
Result & Length & Parameters & Dimension or rate & Lower bound\\
\midrule
\ref{plus} & \(n=2^m-1\) & \(m\ge32\) & \(k=(n-1)/2\) & \(\Omega(2^{m/2}/m^2)\)\\
\ref{plus} & \(n=2^m+1\) & \(m\ge32\) & \(|k-(n-1)/2|\le m\) & \(\Omega(2^{m/2}/m^2)\)\\
\ref{rec-main} & \(n=2^m+1\) & \(m=p_1\cdots p_j,\ j\ge3\) & \(k=(n-1)/2\) & \(n/(81\cdot 2^{2\varphi(m)})\)\\
\ref{growing} & \(n=2^m-1\) & \(\ell=\lfloor H/m^2\rfloor\) & \(k/n\to1/2\) & \(\sim H/(4m^4)\)\\
\ref{plot-main} & \(N=2(2^m\pm1)\) & \(m\ge32\) & \(k=N/2\) & \(\Omega(2^{m/2}/m^2)\)\\
\ref{range:main} & \(n=2^m-1\) & \(x=\lceil\log_2 m\rceil+3\) & \(k=(n-1)/2\) & \(\sim m/\log_2m\)\\
\bottomrule
\end{tabular*}
\par\smallskip
\begin{minipage}{\linewidth}\footnotesize
Here \(p_i\) is the \(i\)th odd prime and \(H=2^{\lfloor m/2\rfloor}\).
In the second row \(k=(n-1)/2\) if \(4\mid m\). In the last row \(m\ge16\).
The symbol \(\sim\) refers to the stated lower bound.
\end{minipage}
\end{table}
\FloatBarrier

\Needspace{9\baselineskip}
\section{Preliminaries}\label{sec:preliminaries}

\subsection{Defining sets and duality}
Unless otherwise stated, \(n\) is odd. Write \(\Z_n=\Z/n\Z\). Choose a primitive \(n\)th root of
unity \(\alpha\) in \(K=\overline{\F}_2\). We identify a binary cyclic code
with its ideal in \(\F_2[X]/(X^n-1)\). The defining set of \(C\) is
\[
 T(C)=\{a\in\Z_n:f(\alpha^a)=0\ \text{for all }f\in C\}.
\]

This is a union of the cosets \(\Cos_a=\{2^ia\bmod n:i\ge0\}\).
Conversely, every union \(T\) defines a code \(C(T)\) whose generator
polynomial is \(\prod_{a\in T}(X-\alpha^a)\). For any such code, the
standard duality formulas~\cite{MS} give
\begin{equation}\label{dual}
 k=\dim C=n-|T|,\qquad T(C^\perp)=\Z_n\setminus(-T),\qquad
 \dim\Hull(C)=|T\setminus(-T)|.
\end{equation}

Here \(\Hull(C)=C\cap C^\perp\), whose defining set is
\(T\cup(\Z_n\setminus(-T))\). Thus \(C\) is linear complementary dual
(LCD) precisely when \(T=-T\). At length \(2^m+1\) this always holds
because \(2^m\equiv-1\pmod n\).

By definition, \(T(A)\subseteq T(B)\) implies \(B\subseteq A\). If \(0\notin T\),
every word of \(C^\perp\) has even weight. We use least nonnegative
representatives for cosets and call the smallest one the coset leader.
For every unit \(v\in\Z_n\), we have \(\Cos_{va}=v\Cos_a\). Thus
multiplication by \(v\) preserves equality and disjointness of cosets.

For odd \(b>1\), let \(\ord_b(2)\) be the multiplicative order of \(2\)
modulo \(b\). We use \(\mu\) for the M\"obius function and \(\Phi_t\)
for the \(t\)th cyclotomic polynomial. The next lemma gives a restriction
on the dimension at length \(2^m+1\).

\Needspace{8\baselineskip}
\begin{lemma}\label{obstruction}
If \(m=p^a\) for an odd prime \(p\) and \(a\ge1\), no binary cyclic code
of length \(2^m+1\) has dimension \(2^{m-1}\).
\end{lemma}
\begin{proof}
Put \(n=2^m+1\). On every nonzero coset, multiplication by \(2^m\) acts as negation and
has order two. Hence the coset size is \(2e\) with \(e\mid m\).
Only a coset of size two can have size prime to \(p\). Since \(3\mid n\),
the two nonzero solutions of \(4x=x\) in \(\Z_n\) form exactly one such
coset. The dimension is the size of the complement of the defining set.
If this size is even, the complement omits zero and has size \(0\) or
\(2\) modulo \(p\). But \(p-1\mid m-1\), so \(2^{m-1}\equiv1\pmod p\).
\end{proof}

\Needspace{12\baselineskip}
\subsection{A distance bound for several steps}
We use the following form of the generalized BCH bound of Roos~\cite{Roos}.
For \(u=1\) it gives the BCH bound~\cite{MS}. For \(u=2\) it gives the
Hartmann--Tzeng bound~\cite{HT} for two steps coprime to \(n\).

\begin{lemma}\label{box}
Let \(r_i\) be nonnegative integers and let \(\gcd(c_i,n)=1\) for \(1\le i\le u\). If
\[
 \left\{b+\sum_{i=1}^u v_ic_i:0\le v_i\le r_i\right\}\subseteq T(C),
\]
then \(d(C)\ge2+\sum_{i=1}^u r_i\).
\end{lemma}
\begin{proof}
Suppose a nonzero word has weight \(w\le1+\sum_i r_i\) and support \(\{t_1,\ldots,t_w\}\).
Set \(z_j=\alpha^{t_j}\). Partition \(\{1,\ldots,w-1\}\) into sets \(I_i\) with \(|I_i|\le r_i\),
allowing empty sets. Expanding the product gives
\[
 0=\sum_{j=1}^w z_j^b\prod_i\prod_{\nu\in I_i}(z_j^{c_i}-z_\nu^{c_i})
  =z_w^b\prod_i\prod_{\nu\in I_i}(z_w^{c_i}-z_\nu^{c_i})\ne0.
\]
The last inequality holds because \(z\mapsto z^{c_i}\) permutes the \(n\)th roots of unity.
\end{proof}

\Needspace{9\baselineskip}
\subsection{Coset counts and binary weights}
For \(n=2^m-1\), represent the exponents by \(m\)-bit words other than
the all-one word. Multiplication by two rotates a word, and negation of
a nonzero exponent complements it. Write \(\wt(a)\) for its binary weight.
For \(1\le i<m\) and \(0\le t<m\), define
\[
 E_i=\{a\in\Z_n:\wt(a)=i\},\qquad E_{\le t}=\bigcup_{i=1}^{t}E_i.
\]
Each \(E_i\) is a union of cosets, with \(|E_i|=\binom mi\) and
\(-E_i=E_{m-i}\).

At length \(n=2^m-1\), the size of a coset equals the least period of its
binary words. We use the following counts to choose how many cosets of each
size to include. The selected cosets need not have odd weight.

For \(e\mid m\), let \(N_e\) be the number of odd-weight words of least period \(e\) among
the integers \(0,\ldots,n-1\) written with \(m\) bits. Rotation preserves weight. The excluded
all-one word has odd weight precisely when \(m\) is odd. Hence \(N_1=0\), \(e\mid N_e\),
and
\begin{equation}\label{range:quota}
 \sum_{e\mid m}N_e=2^{m-1}-(m\bmod 2).
\end{equation}
If \(m/e\) is even, then \(N_e=0\). Otherwise, \(N_e\le2^{e-1}\) since the first \(e\)
bits have odd weight. For any length \(e\), fewer than \(2^{\lfloor e/2\rfloor+1}\) words
have smaller period, by summing \(2^j\) over \(1\le j\le\lfloor e/2\rfloor\). In particular,
\[
 N_m\ge2^{m-1}-2^{\lfloor m/2\rfloor+1}.
\]

We also use the binary weights of the defining exponents to bound both distances from above.
\Needspace{5\baselineskip}
\begin{lemma}\label{rm}
For \(1\le t\le u\le m-2\), if \(E_{\le t}\subseteq T\subseteq E_{\le u}\), then
\[
 d(C(T))\le2^{u+1}-1,\qquad d(C(T)^\perp)\le2^{m-t}.
\]
\end{lemma}
\begin{proof}
Index coordinates by \(x=\alpha^i\in\F_{2^m}^*\). On any binary affine subspace of dimension
\(v\), the function \(x^a\) has degree at most \(\wt(a)\) in its \(v\) binary coordinates,
since \(x^a\) is a product of Frobenius powers. When \(\wt(a)<v\), its sum over the subspace
is zero because each monomial omits a coordinate. For \(T\), take a linear subspace of
dimension \(u+1\) and delete the origin. Its indicator lies in \(C(T)\) since every \(a\in T\)
is positive. For the dual, \(T(C(T)^\perp)\subseteq\{0\}\cup E_{\le m-t-1}\). Use an affine
subspace of dimension \(m-t\) avoiding zero. Its indicator also satisfies the check at
exponent zero.
\end{proof}

\Needspace{10\baselineskip}
\section{Interpolation on rectangular sets of zeros}\label{sec:grid}
Let \(n=2^m\pm1\), and let \(s,h,H\) be as in~\eqref{eq:notation}.
A rectangle of zeros with steps \(v\) and \(qv\) gives a system of
equations at the points \((z,z^q)\) associated with the support of a
codeword. When \(q=2H\) or \(4H\), the residue of \(q^2\) modulo \(n\)
has a representative of small absolute value. We use this fact to
separate one point from the others. The resulting bound on the weight
is quadratic in the shorter side of the rectangle.

\subsection{Interpolation at common zeros}

The bidegree of a nonzero polynomial \(P(X,Y)\) is \((\deg_XP,\deg_YP)\). Bounds on bidegrees
are coordinatewise. A polynomial separates a point of a finite set if its value there is
nonzero and its values at all other points are zero.

\Needspace{5\baselineskip}
\begin{lemma}\label{sep}
Let \(f,g\in K[X,Y]\) be coprime, of bidegrees \((a,b)\) and \((c,d)\). On any nonempty
finite set of distinct common zeros, each point can be separated by a polynomial of bidegree
at most
\[
 (a+c-1,\ b+d-1).
\]
\end{lemma}
\begin{proof}
The common affine zeros are finite. Indeed, applying the univariate Euclidean algorithm
over \(K(X)\) and clearing denominators gives a nonzero element of \((f,g)\cap K[X]\),
and likewise for \(K[Y]\). Also \(a+c,b+d\ge1\).

We first arrange that the leading coefficients in \(X\) are coprime polynomials in \(Y\)
of degrees exactly \(b,d\), and likewise with the variables interchanged. Choose \(\lambda,\mu\)
outside the two coordinate projections of the common zeros. Choose them also so that \(f(\lambda,Y),g(\lambda,Y),f(X,\mu),g(X,\mu)\)
have full degrees and \(f(\lambda,\mu)g(\lambda,\mu)\ne0\). These are finitely many nonzero
polynomial conditions over the infinite field \(K\).

Substitute \(X=\lambda+1/U,\ Y=\mu+1/V\), and multiply the transformed polynomials by \(U^aV^b,U^cV^d\),
respectively. The two leading coefficients in \(U\) are \(V^bf(\lambda,\mu+1/V)\) and
\(V^dg(\lambda,\mu+1/V)\). Both have full degree. Neither has a zero at \(V=0\), and a
common nonzero root would give a common point on \(X=\lambda\). The same reasoning applies
to \(V\). A separator of bidegree at most \((A,B)\) pulls back with the same bounds after
multiplication by \((X-\lambda)^A(Y-\mu)^B\), which does not affect separation. Rename
the new variables \(X,Y\).

Start with any separator, for instance a product of lines through the other points avoiding
the specified point. Put \(B=\max\{\deg_Y P,b+d-1\}\) for this separator \(P\). Write \(u,v\)
for the leading coefficients in \(X\). For each \(M\ge b+d-1\),
\[
 K[Y]_{\le M}=u K[Y]_{\le M-b}+v K[Y]_{\le M-d}.
\]
Indeed the intersection is \(uv K[Y]_{\le M-b-d}\), and dimensions give equality, with
negative bounds denoting the zero space.

For a term of highest \(X\)-degree \(i\ge a+c\), express its coefficient as \(uU+vV\) using
\(M=B\). Subtract \(X^{i-a}Uf+X^{i-c}Vg\). The values on the common zeros do not change
and the \(Y\)-degree stays at most \(B\). Repeat until the \(X\)-degree is at most \(a+c-1\).
Interchanging the variables and using \(M=a+c-1\) reduces the \(Y\)-degree to at most
\(b+d-1\) without increasing the \(X\)-bound.
\end{proof}

\Needspace{9\baselineskip}
\subsection{A quadratic distance bound}
\begin{theorem}\label{grid}
Let \(C\) be a binary cyclic code of length \(n=2^m\pm1\).
Let \(q=cH\), where \(c\in\{2,4\}\), and suppose that
\(1\le\ell\le H/c^2\) and \(\gcd(v,n)=1\). If, for some \(b\in\Z_n\),
\begin{equation}\label{rectangle}
 \{b+v(i+qj)\bmod n:0\le i\le H-2,\ 0\le j\le\ell\}\subseteq T(C),
\end{equation}
then \(d(C)\ge M(\ell)\), where \(M(\ell)=\binom{\lfloor\ell/2\rfloor+2}{2}\).
\end{theorem}
\begin{proof}
Let \(t=\lfloor \ell/2\rfloor\). For \(t=0\) the assertion holds trivially. Assume \(t\ge1\) and suppose
a nonzero codeword of weight \(w<M(\ell)\) has support \(\{u_1,\ldots,u_w\}\). Set \(z_\nu=\alpha^{vu_\nu}\)
and \(c_\nu=\alpha^{bu_\nu}\), where \(\alpha\) has order \(n\). The \(z_\nu\) are distinct.
For every polynomial \(P\) of bidegree at most \((H-2,\ell)\), the zeros imply
\begin{equation}\label{moment}
 \sum_{\nu=1}^w c_\nu P(z_\nu,z_\nu^q)=0 .
\end{equation}
Since \(w<M(\ell)=\binom{t+2}{2}\), evaluation at these \(w\) points
has a nontrivial kernel on the space of polynomials of total degree at
most \(t\). Choose a nonzero polynomial \(A\) of least total degree in
this kernel. Take an irreducible factor \(f\) over \(K\), write \(A=fB\), and choose a point where \(B\ne0\),
possible by minimality. Write \((a,b')\) for the bidegree of \(f\), and \(d_f\) for its
total degree. It suffices to separate the chosen point from the other points
on \(f=0\) and multiply the separator by \(B\). Indeed, \(B\) is zero
at every sample point off this curve.

\smallskip\noindent\emph{A second equation.}\enspace
Put \(j_0=c^2\) for even \(m\) and \(j_0=c^2/2\) for odd \(m\). Then \(q^2\equiv j_0\)
for \(2^m-1\), and \(q^2\equiv-j_0\) for \(2^m+1\). Raise the coefficients of \(f\) to
the \(q\)th power to form \(f^{[q]}\). The points on \(f\) also satisfy \(g(z,z^q)=0\),
where
\[
 g(X,Y)=\begin{cases}
 f^{[q]}(Y,X^{j_0}) & n=2^m-1,\\
 X^{j_0 b'}f^{[q]}(Y,X^{-j_0}) & n=2^m+1.
 \end{cases}
\]
Neither \(X\) nor \(Y\) divides \(f\), since the selected point has nonzero coordinates.
Thus \(g\) has bidegree \((j_0 b',a)\). If \(f\nmid g\), Lemma~\ref{sep} and multiplication
by \(B\) give a separator of bidegree at most \((t+j_0t-1,2t-1)\le(H-2,\ell)\), contradicting~\eqref{moment}.
Here \(2t\le \ell\), \(j_0\le c^2\) and \(c^2\ell\le H\).

Suppose \(f\mid g\). Since \(j_0\) is a power of two, \(g=\eta f^r\) for some \(\eta\ne0\).
Indeed \(g(X,Y^{j_0})\) is the \(j_0\)th power of an irreducible polynomial, by taking
\(j_0\)th roots of the coefficients, exchanging variables and, for the plus sign, reversing
one variable. Reversal preserves irreducibility here since the variable is not a factor.
Nonassociate irreducibles remain coprime upon replacing \(Y\) by \(Y^{j_0}\), as their
common zeros are finite and the substitution has finite fibers. Thus \(g\) has only one
irreducible factor up to multiplication by a scalar.

\smallskip\noindent\emph{The exceptional factor.}\enspace
Comparing bidegrees gives \(ra=j_0b'\), \(rb'=a\). Therefore \(a,b'>0\), \(r^2=j_0\), and
only even \(m\) is possible. Now \(r=c\) and \(a=cb'\). As \(g=\eta f^c\), all \(Y\)-exponents
of \(g\) are multiples of \(c\). They are precisely the \(X\)-exponents of \(f\). Consequently
\(f(X,X^q)\) is a \(c\)th power. It is nonzero since \(a<q\), so different monomials give
different powers of \(X\). Its degree is at most \(c b'(H+1)\). Thus at most \(b'(H+1)\)
of our points lie on \(f\).

Put \(U=H-1-t\), \(V=\ell+1-t\). In the space of polynomials of bidegree at most \((U,V)\),
the codimension of the multiples of \(f\) is
\[
 \begin{aligned}
 &(U+1)(V+1)-(U-a+1)(V-b'+1)\\
 &\quad=b'\{H-t+c(\ell+2-t)-a\}>b'(H+1).
 \end{aligned}
\]
Here \(a\le t,\ 2t\le \ell\) and \(c\ge2\). The sample points on \(f=0\) impose at most
\(b'(H+1)\) linear conditions. Thus some polynomial of bidegree at most \((U,V)\) is zero
at all these points and is coprime to \(f\). Apply Lemma~\ref{sep} to this polynomial and
\(f\). Multiplication by \(B\) gives a separator with bidegree at most
\[
 (a+U-1+t-d_f,\ b'+V-1+t-d_f)\le(H-2,\ell).
\]
This again contradicts~\eqref{moment}, since the coefficient \(c_\nu\) of the selected point is nonzero.
\end{proof}

Applied directly to~\eqref{rectangle}, the Hartmann--Tzeng bound~\cite{HT} gives \(H+\ell\).
When \(\ell=\Theta(H/m)\), we have \(M(\ell)\sim\ell^2/8\), and hence
\(M(\ell)/(H+\ell)=\Theta(H/m^2)\to\infty\).

\subsection{Choosing the two sets of zeros}
Assume \(m\ge32\). Set \(\delta=0\) for \(n=2^m-1\) and \(\delta=1\) for \(n=2^m+1\). Define
\[
 g=\lceil\log_2 m\rceil+4,\quad \ell=2^{h-4-g}-1,\quad
 J=H/8,\quad b=\delta+2^{m-2}+H.
\]
Then \(1\le \ell\le H/16\). We prescribe two sets of nonzero exponents
\[
 \cB=\{1,\ldots,J-1\},\qquad
 \cG=\{b+i+4Hj:0\le i\le H-2,\ 0\le j\le \ell\}.
\]
If \(T\) is a union of cosets containing \(\cB\) and avoiding \(-\cG\), the BCH bound and
Theorem~\ref{grid} applied to \(C(T)^\perp\) imply
\begin{equation}\label{pair}
 d(C(T))\ge J,\qquad d(C(T)^\perp)\ge M(\ell),\qquad
 R(C(T))\ge \frac{J M(\ell)}{n}
 =\Theta\left(\frac{2^{m/2}}{m^2}\right).
\end{equation}
Indeed \(2^g\) lies in \([16m,32m)\) and \(\ell=\Theta(H/m)\).

\smallskip\noindent\emph{Rotation model.}\enspace
For each nonzero \(a\bmod n\) write \(a-\delta\) in \(m\) bits. For the minus sign, doubling
rotates the bits. For the plus sign, doubling rotates the bits and complements the bit
crossing the boundary. Indeed, if \(u=a-1\), the new word is \(2u+1\) when \(u<2^{m-1}\),
and \(2u-2^m\) otherwise. Thus we can work on the circle \(u\bar u\) for the plus sign.
For both signs, negation complements the bits.

\smallskip\noindent\emph{Disjointness.}\enspace
Number the bits from zero, starting with the least significant bit. In the word for \(a\in\cG\), bits \(s,s+1\) are \(1,0\), and bits
\(m-2,m-1\) are \(1,0\). The \(g\) bits immediately before bit \(m-2\) are zero. Between
the two fixed pairs there are \(h-4\) and \(s\) free positions at most. Each pair contributes
at most one bit at either end of a run, also across the complemented boundary. Hence all
cyclic runs have length at most \(s+2\). Every exponent of \(\cB\) has at
least \(h+3\) leading zeros. Thus the cosets meeting \(\cB\) are disjoint from those meeting
\(-\cG\).

\smallskip\noindent\emph{Coset sizes.}\enspace
For the minus sign an orbit of size \(e>1\) is a word of least period \(e\mid m\) repeated
to length \(m\). For the plus sign the shift by \(m\) is complementation. Its square is
the identity and it has order two on every nonzero orbit. Hence the orbit has size \(2e\)
with \(e\mid m\) and \(m/e\) odd, and a shift by \(e\) complements the word. It is determined
by the first \(e\) bits. In both cases, the long zero run in \(\cB\) forces \(e=m\), since
every proper divisor is at most \(m/2\).

Write \(r_e=e\) or \(2e\), respectively. No coset with \(e<g\) meets \(-\cG\). For the
minus sign the run of \(g\) zeros followed by a one excludes such periods. For the plus
sign two bits \(e\) positions apart in that run would have to be complementary. The same
holds with the bits complemented. For \(e\ge g\), fixing that run at one position fixes
\(g\) independent bits among the \(e\) coordinates. Thus at most
\[
 r_e2^{e-g}\le2^{e-3}
\]
words of this type belong to forbidden cosets. Here we counted all elements of each forbidden coset.

Call a nonzero exponent of coset size \(r_e\) an exponent of type \(e\). Let \(M_e\) count
these exponents, and write \(c_e=M_e/r_e\) for their number of cosets. For the minus sign
omit \(e=1\). For \(e\ge g\ge9\), at most \(\sum_{d=1}^{\lfloor e/2\rfloor}2^d\) of the
\(2^e\) words have smaller type, so \(M_e>2^e-2^{\lfloor e/2\rfloor+1}\). This also holds
for the plus sign, since a smaller type \(d\) requires \(d\mid e\) and \(e/d\) odd.

\smallskip\noindent\emph{Ordering the cosets.}\enspace
Order the cosets of each type by putting those meeting \(\cB\) first, those meeting \(-\cG\)
last, and breaking ties by the smallest representative. Both the first \(\lfloor c_e/2\rfloor\)
and the first \(\lceil c_e/2\rceil\) cosets include every prescribed coset and avoid every
forbidden one. Indeed for \(e\ge g\) the forbidden fraction is less than \(1/2\), and for
\(e<g\) there is no forbidden coset. The prescribed cosets have type \(m\) and occupy at
most \(2m(J-1)<2^{m-3}<M_m/2\) elements.

\Needspace{9\baselineskip}
\subsection{Dimensions for the two lengths}
\begin{theorem}\label{plus}
Let \(m\ge32\), \(J=H/8\) and \(\ell=2^{h-8-\lceil\log_2 m\rceil}-1\).
For each of the following lengths there exists a binary cyclic code \(C\)
with the stated parameters.
\begin{enumerate}
\item For \(n=2^m-1\), one can take \(k=(n-1)/2\). The two distances satisfy
\[
 (d,d^\perp)\ge
 \begin{cases}
 (J,M(\ell))&\text{if }m\text{ is even},\\
 (M(\ell),J)&\text{if }m\text{ is odd}
 \end{cases}
\]
componentwise.
\item For \(n=2^m+1\), one can take \(C\) LCD with
\[
 |k-(n-1)/2|\le m,\qquad d\ge J,\qquad d^\perp\ge M(\ell).
\]
If \(4\mid m\), one can take \(k=(n-1)/2\).
\end{enumerate}
In either case \(R(C)\ge JM(\ell)/n=\Theta(2^{m/2}/m^2)\).
\end{theorem}
\begin{proof}
For \(n=2^m-1\), omit the zero coset. For each \(e>1\) dividing \(m\), take the first \(N_e/e\) cosets
in the above order, with \(N_e\) as in~\eqref{range:quota}.
For \(e<g\) all cosets are available. For \(e\ge g\) the number of available exponents
exceeds \(2^e-2^{\lfloor e/2\rfloor+1}-2^{e-3}>2^{e-1}\ge N_e\). At \(e=m\), \(N_m\ge2^{m-1}-2^{\lfloor m/2\rfloor+1}>2m(J-1)\),
so all prescribed cosets are included. Denote the resulting code by \(F=C(T)\). By~\eqref{range:quota}
and~\eqref{pair}, \(C=F\) for even \(m\) and \(C=F^\perp\) for odd \(m\) give the first
assertion.

For \(n=2^m+1\), select half the cosets of each type, rounding as follows.
Include \(0\) in \(T\). At each odd \(c_e\), rounding up or down changes the discrepancy
from half of the nonzero positions by \(\pm e\). Choose the sign opposite to the current
discrepancy, keeping it at most \(m\) in absolute value. Since \(2^m\equiv-1\pmod n\),
every binary defining set is closed under negation and the code is LCD.

If \(4\mid m\), put \(a=\nu_2(m)\ge2\). Every eligible \(e\) has \(\nu_2(e)=a\). Counting
all \(e\)-bit words on the complemented circle gives
\[
 2^e=\sum_{\substack{d\mid e\\e/d\text{ odd}}} M_d,\qquad
 M_e=\sum_{\substack{d\mid e\\e/d\text{ odd}}}\mu(e/d)\,2^d .
\]
Since \(d\ge2^a\ge a+2\), \(2^{a+2}\mid M_e\). Thus \(c_e=M_e/(2e)\) is even and no rounding is needed.
\end{proof}

At length \(2^m+1\), Lemma~\ref{obstruction} rules out
\(k=(n-1)/2\) for every odd prime power \(m\). Section~\ref{sec:recursion}
gives an infinite sequence of odd \(m\) for which this dimension is possible.

\Needspace{5\baselineskip}
\begin{example}
Let \(m=96\). Then \(J=2^{45}\), \(\ell=2^{33}-1\) and \(M(\ell)=2^{63}+2^{31}\). For both
\(n=2^{96}-1\) and \(n=2^{96}+1\), Theorem~\ref{plus} gives \(k=(n-1)/2\) and
\[
 R(C)\ge \frac{2^{45}(2^{63}+2^{31})}{2^{96}\pm1}>4096 .
\]
\end{example}

\Needspace{11\baselineskip}
\section{Recursive construction at length \texorpdfstring{\(2^m+1\)}{2 to the power m plus 1}}\label{sec:recursion}

For odd \(m\), the rounding argument in Theorem~\ref{plus} need not give
dimension \(2^{m-1}\) at length \(2^m+1\). We use the projection and
repetition steps of Xu and Fang~\cite{XF} and choose a constituent code
separately for each orbit of units. The main point is to balance the
dimensions of these constituents while retaining a common lower bound
on the two distances.

\Needspace{5\baselineskip}
\begin{theorem}\label{rec-main}
Let \(p_1=3,p_2=5,\ldots\) be the odd primes in increasing order. For \(j\ge3\), put \(m=\prod_{i=1}^j p_i\)
and \(n=2^m+1\). There exists a binary cyclic LCD code of length \(n\) with
\begin{equation}\label{main}
 k=\frac{n-1}{2}=2^{m-1},\qquad
 \min\{d,d^\perp\}\ge\frac{n}{9\cdot2^{\varphi(m)}} .
\end{equation}
In particular, \(d,d^\perp\) and \(R(C)\) are all \(n^{1-o(1)}\) as \(j\to\infty\).
\end{theorem}

\subsection{The defining set and the distance recursion}
We first describe the recursion for an arbitrary odd integer \(m\ge1\)
and \(n=2^m+1\). At a node \((a,r)\) with \(a\mid n\), we
construct \(T\subseteq\Z_a\) such that \(2^rT=T\). The root is \((n,1)\). For a primitive
\(a\)th root \(\gamma\), denote by \(\Delta_a(T)\) the least weight of a nonzero vector
over \(K\) whose polynomial is zero at \(\gamma^i\) for each \(i\in T\). Set \(\Delta_a(\Z_a)=\infty\)
and
\[
 \delta_a(T)=\min\{\Delta_a(T),\Delta_a(\Z_a\setminus T)\}.
\]
Multiplying the frequencies by a unit permutes the coordinates. In particular, \(\delta_n(T)\)
is a lower bound for both binary distances by~\eqref{dual}.

\smallskip\noindent\emph{Terminal nodes.}\enspace
If \(a\mid 2^r-1\), choose an odd integer \(c\) with \(|c|\le a\) and take \((a+c)/2\)
consecutive residues for \(T\). Its complement is also consecutive. Any interval of \(t\) zeros gives a Vandermonde check
matrix whose restriction to any \(t\) coordinates is nonsingular.
Applying this observation to both intervals gives
\begin{equation}\label{terminal}
 2|T|-a=c,\qquad \delta_a(T)\ge(a-|c|)/2+1.
\end{equation}
This includes \(a=1\), when \(T\) is empty or full.

\smallskip\noindent\emph{Recursive step.}\enspace
If \(a\nmid 2^r-1\), among the exact prime power divisors \(b=p^e\) of \(a\) with \(\ord_b(2)\nmid r\),
choose one of largest order, breaking ties by the larger \(b\). Write
\[
 A=a/b,\qquad L=\ord_b(2^r)=\frac{\ord_b(2)}{\gcd(r,\ord_b(2))}.
\]
Here \(p^e\mid a\) and \(p^{e+1}\nmid a\), so \(\gcd(A,b)=1\). Represent position \(t\)
by \((u,v)=(t\bmod A,t\bmod b)\) and frequency \(bi+Aj\bmod a\) by \((i,j)\). With \(\alpha=\gamma^b\)
and \(\beta=\gamma^A\),
\[
 \gamma^{(bi+Aj)t}=\alpha^{iu}\beta^{jv}.
\]
Use the induced characters at each child. Let \(\mathcal{J}\) contain the least representative of
each orbit of \(\Z_b^*\) under multiplication by \(2^r\). Construct \(T_0\) at \((a/p,r)\)
and, independently for each \(j\in \mathcal{J}\), construct \(T_j\) at \((A,rL)\). In the first child
use frequency coordinates in \(\Z_A\times\Z_{b/p}\). Set
\begin{equation}\label{recset}
 T=\{(i,pj'):(i,j')\in T_0\}
 \ \cup\!
 \bigcup_{j\in \mathcal{J}}\bigcup_{t=0}^{L-1}
 \{(2^{rt}i,2^{rt}j):i\in T_j\}.
\end{equation}
All child lengths are smaller than \(a\). Each unit orbit has size \(L\) and \(2^{rL}T_j=T_j\).
Thus~\eqref{recset} gives \(2^rT=T\) by induction.

\Needspace{5\baselineskip}
\begin{lemma}\label{split}
The set in~\eqref{recset} satisfies
\[
 \delta_a(T)\ge\min\left\{p\,\delta_{a/p}(T_0),\
                      \min_{j\in \mathcal{J}}\delta_A(T_j)\right\}.
\]
\end{lemma}
\begin{proof}
Let \(f=(f_{u,v})\ne0\) have Fourier transform zero on \(T\). For each \(j\in\Z_b\), put
\(w_u(j)=\sum_{v=0}^{b-1}f_{u,v}\beta^{jv}\). If \(w(2^{rt}j)\ne0\) for some \(j\in \mathcal{J}\) and \(0\le t<L\),
its transform in the first coordinate is zero on \(2^{rt}T_j\). Hence
\[
 \wt(f)\ge\wt(w(2^{rt}j))\ge\Delta_A(2^{rt}T_j)=\Delta_A(T_j).
\]
Otherwise only multiples of \(p\) occur in the inverse transform of each row. Thus \(f_{u,v+b/p}=f_{u,v}\).
Retaining one period of each row gives a nonzero vector of length \(a/p\). Its transform
at \((i,j')\), multiplied by \(p\), equals the original transform at \((i,pj')\). Since
\(p\) is odd, the shorter vector has transform zero on \(T_0\). Its weight is \(\wt(f)/p\).
Applying the same argument to the complement proves the lemma.
\end{proof}

\subsection{Bounding the product of projected factors}
Call the step to \(a/p\) a repetition and a step to \(A\) a projection. For a path \(\pi\)
from the root to a leaf, let \(P_\pi\) be the product of the factors \(b\) used in its
projections. A repetition preserves the lower bound on \(\delta_a(T)/a\), whereas a projection
divides the corresponding child bound by \(b\). If every leaf has \(\delta_a(T)\ge a/3\),
Lemma~\ref{split} gives
\begin{equation}\label{path}
 \min\{d,d^\perp\}\ge\frac{n}{3\max_\pi P_\pi}.
\end{equation}

\Needspace{5\baselineskip}
\begin{lemma}\label{factor}
For an odd \(m\) and a prime power \(b=p^e\mid 2^m+1\), write \(\ord_b(2)=2u\). Then \(u\mid m\)
and \(b\le3\cdot2^{\varphi(u)}\). Every path in~\eqref{recset} satisfies \(P_\pi\le3\cdot2^{\varphi(m)}\).
\end{lemma}
\begin{proof}
Since \(2^m\equiv-1\pmod b\), the order divides \(2m\) but does not divide \(m\). Write
\(\ord_p(2)=2f\) and \(E=\nu_p(2^f+1)\), where \(\nu_p\) denotes the \(p\)-adic valuation.
For odd \(v\), the binomial expansion gives
\[
 \nu_p(2^{fv}+1)=E+\nu_p(v),\qquad
 u=fp^i,\qquad i=\max\{0,e-E\}.
\]
Indeed, raising an integer congruent to \(-1\) modulo \(p\) to an odd power prime to \(p\)
preserves the valuation of its sum with one. Raising it to the \(p\)th power increases
that valuation by one. Also \(p^E\mid\Phi_{2f}(2)\), since \(2\) has order \(2f\) modulo
\(p\). For odd \(v\), M\"obius inversion gives
\[
 \Phi_{2v}(2)=2^{\varphi(v)}\prod_{d\mid v}(1+2^{-d})^{\mu(v/d)}.
\]
The absolute value of the logarithm of the product is at most \(\sum_{d\ {\rm odd}}2^{-d}=2/3<\ln2\). Hence
\begin{equation}\label{phi}
 2^{\varphi(v)-1}<\Phi_{2v}(2)<2^{\varphi(v)+1}.
\end{equation}
This proves the bound on \(b\) if \(i=0\). If \(i\ge1\), then \(p^i\mid 2^{\varphi(p^i)}-1\).
For \(f=1\), we have \(p=3\), \(E=1\) and \(b=3p^i\). For \(f>1\), \(2f\mid p-1\), so
\[
 \varphi(u)=\varphi(f)\varphi(p^i)\ge\varphi(f)+\varphi(p^i),\qquad
 b\le p^i\Phi_{2f}(2)<2^{\varphi(u)+1}.
\]

The first projection changes \(r=1\) to \(2u\). Thereafter suppose \(r=2t\) and the product
so far is at most \(3\cdot2^{\varphi(t)}\). A repetition changes neither quantity. The
next projected factor has order \(2u\) with \(u\nmid t\) and \(u\le t\), since the first
projection used a factor of largest order and reducing a prime power cannot increase its
order. Put \(v=\lcm(t,u)\). Then \(t,u\) are distinct proper divisors of the odd integer
\(v\), both greater than one. Each proper divisor \(w\) satisfies \(\varphi(w)\le\varphi(v)/2\),
with equality possible only if \(w=v/3\) and \(3\nmid w\). By parity,
\[
 \varphi(t)+\varphi(u)+2\le\varphi(v),\qquad
 9\cdot2^{\varphi(t)+\varphi(u)}\le\tfrac94\,2^{\varphi(v)}.
\]
The new parameter is \(2v\). This proves the induction, and \(v\mid m\) gives the claim.
A path without projections has product one.
\end{proof}

\subsection{Choosing the dimension exactly}
\begin{proof}[Proof of Theorem~\ref{rec-main}]
For each leaf \(\lambda\), denote its parameters by \((a_\lambda,r_\lambda,c_\lambda)\).
In~\eqref{recset}, the first child occurs once and each child indexed by \(j\in \mathcal{J}\) occurs
\(L\) times. The product of these multiplicities on a path is \(r_\lambda\), and every
update replaces \(r\) by \(\lcm(r,\ord_b(2))\) or leaves it unchanged. Thus
\begin{equation}\label{weights}
 r_\lambda\mid2m,\qquad n=\sum_\lambda r_\lambda a_\lambda,\qquad
 2|T|-n=\sum_\lambda r_\lambda c_\lambda .
\end{equation}
The unique path using only repetitions ends at \((1,1)\). Choose \(c=1\) there. At every
other leaf, \(r_\lambda=2u_\lambda\) with \(u_\lambda\mid m\). There are an even number
of such leaves since all \(u_\lambda a_\lambda\) are odd and their sum is \(2^{m-1}\).
It remains to choose odd \(c_\lambda\) such that
\begin{equation}\label{balance}
 \sum_{r_\lambda>1}u_\lambda c_\lambda=0,\qquad
 \delta_{a_\lambda}(T_\lambda)\ge a_\lambda/3 .
\end{equation}

\smallskip\noindent\emph{Reserving leaves.}\enspace
Follow the path of repetitions until a specified \(b\) is selected, project once, and then
take only repetitions. The resulting leaf has \(r_\lambda=\ord_b(2)\). Every prime power
dividing \(n\) occurs on the path of repetitions because each repetition lowers its exponent
by one. Since \(105\mid m\), we can reserve the following leaves, using distinct unit orbits
when \(b=43\).
\begin{center}
\begin{tabular}{@{}lrrrrr@{}}
\toprule
\(b\)&3&9&11&43&331\\
\(\ord_b(2)\)&2&6&10&14&30\\
\(\varphi(b)/\ord_b(2)\)&1&1&1&3&11\\
\(u_\lambda\)&1&3&5&7&15\\
Leaves reserved&1&1&1&3&1\\
\bottomrule
\end{tabular}
\end{center}
At \(b=331\), the factors of \(33=2^5+1\) still divide the current length because their
orders are smaller than \(30\). These orders divide \(30\), so the factors remain after
the projection and \(a_\lambda\ge33\).

Write \(m_i=p_1\cdots p_i\). For each \(3\le i<j\), we also reserve a leaf with \(u_\lambda=m_i\)
and \(a_\lambda\ge2^{m_i/3}+1\). To see this, put \(u=m_i\). There is a prime \(p\) with
\(\ord_p(2)=2u\). Indeed, for \(p\mid\Phi_{2u}(2)\), write \(\ord_p(2)=2f\), \(D=u/f\)
and \(E=\nu_p(2^f+1)\). By the valuation formula in Lemma~\ref{factor},
\[
 \nu_p(\Phi_{2u}(2))=\sum_{t\mid D}\mu(D/t)(E+\nu_p(t)).
\]
If \(D>1\), the constant term cancels. Substituting \(\nu_p(t)=\sum_{a\ge1,\,p^a\mid t}1\)
gives one if \(D\) is a positive power of \(p\) and zero otherwise. If every such \(f\)
were smaller than \(u\), then \(\Phi_{2u}(2)\mid u\). But \(u\ge105\) is odd and squarefree,
so~\eqref{phi} gives
\[
 \Phi_{2u}(2)>2^{\varphi(u)-1}\ge2^{\sqrt u-1}>u.
\]
Choose such a prime of order \(2u\) and project at \(b=p\). Every prime power dividing
\(2^{u/3}+1\) has order dividing \(2u/3\). The same argument as for \(331\) gives the required
length.

\smallskip\noindent\emph{Balancing the sum.}\enspace
Initialize \(z=0\). For each unreserved leaf with \(r_\lambda>1\), choose \(c_\lambda=\pm1\) so that the new
term has sign opposite to the partial sum \(z\), with either sign allowed at zero.
After each choice replace \(z\) by \(z+u_\lambda c_\lambda\). Then
\(|z|\le m\). Use the reserved leaves of weights \(u=m_i\) for \(i=j-1,\ldots,2\) in that
order. If \(|z|\le m_{i+1}=up_{i+1}\), the odd integers from \(-p_{i+1}\) to \(p_{i+1}\)
are spaced by two. Choose one of them, \(c\), with
\[
 |z+uc|\le u,\qquad |c|\le p_{i+1}.
\]
For \(u=15\), we have \(|c|\le7\) and \(a_\lambda\ge33\). For \(u\ge105\), every prime
divisor of \(2u+1\) exceeds \(p_i\), so
\[
 |c|\le p_{i+1}\le2u+1\le (2^{u/3}+1)/3\le a_\lambda/3.
\]
Thus~\eqref{terminal} gives the required distance. Six leaves remain. Since the number
of summands already used is even, \(z\) is even and \(|z|\le15\). The inclusion
\[
 \{-14,-12,\ldots,12,14\}\subseteq\{\pm1\pm3\pm5\pm7\pm7\pm7\}
\]
allows us to cancel \(z\) using only signs. Now~\eqref{weights} gives \(2|T|-n=1\). The
distance bound follows from~\eqref{path} and Lemma~\ref{factor}. Finally,
\[
 \frac m{\varphi(m)}=\prod_{i=1}^j(1-1/p_i)^{-1}
 \ge\sum_{\substack{1\le a\le p_j\\a\ {\rm odd}}}\frac1a\longrightarrow\infty.
\]
Hence \(\varphi(m)=o(m)\), which proves the asymptotic assertions.
\end{proof}

\smallskip\noindent\emph{Allowing a deviation in dimension.}\enspace
For any odd multiple \(m\) of \(105\), choosing only \(c_\lambda=\pm1\) greedily in~\eqref{weights}
keeps \(|2k-n|\le2m\). Every terminal bound is then at least \(a/2\). Since \(\varphi(m)/m\le16/35\),
we obtain
\[
 \min\{d,d^\perp\}\ge\frac{n}{6\cdot2^{\varphi(m)}},\qquad
 R(C)>\frac{2^{3m/35}}{36}.
\]

\Needspace{5\baselineskip}
\begin{example}\label{ex105}
For \(m=105\), the exact prime power factors of \(n\) and their orders are as follows.
\begin{center}\small\setlength{\tabcolsep}{3.4pt}
\begin{tabular}{@{}lrrrrrrrrrr@{}}
\toprule
\(b\)&9&11&43&211&281&331&5419&86171&664441&1564921\\
\(\ord_b(2)\)&6&10&14&210&70&30&42&70&210&210\\
\bottomrule
\end{tabular}
\end{center}
Let \(F(a,r)\) be the maximum product of projected factors below \((a,r)\). With the same
\(b,p,L\) as in~\eqref{recset},
\[
 F(a,r)=\begin{cases}
 1& a\mid2^r-1,\\
 \max\{F(a/p,r),bF(a/b,rL)\}&a\nmid2^r-1.
 \end{cases}
\]
This gives \(F(n,1)=86171\cdot5419=466960649\). Repeating at all three factors of order
\(210\) and projecting at \(86171\) and \(5419\) attains this value. Hence \(k=2^{104}\)
and
\[
 \min\{d,d^\perp\}\ge\left\lceil\frac{2^{105}+1}{3\cdot466960649}\right\rceil
 >2^{74},\qquad R(C)>2.06\cdot10^{13}.
\]
\end{example}

\Needspace{10\baselineskip}
\section{Nested codes obtained by deleting cosets}
\label{sec:deletion}

Consider the nested family introduced in~\cite[Section~3.5]{Song}.
Each deletion adds a row to a rectangle of zeros of the dual code.
We ask how the normalized distance product depends on the number
\(\ell\) of deleted rows. Propositions~\ref{fixed} and~\ref{growing}
treat fixed and growing values of \(\ell\), respectively.

Throughout this section \(n=2^m-1\). Assume \(m=2s+1\ge7\) or \(m=2s\ge8\). Define
\begin{equation*}
 v=\begin{cases}2H-1,&m\text{ odd},\\1,&m\text{ even},\end{cases}
 \qquad
 W=\begin{cases}
       \displaystyle E_{\le s-2}
                      \cup E_{s+1}\cup E_{s+2},&m=2s+1,\\[3pt]
       \displaystyle E_{\le s-1},&m=2s.
    \end{cases}
\end{equation*}
Let
\begin{equation*}
 B=\bigcup_{b=1}^{2^{h+1}-2}\Cos_{vb},\qquad
 T_0=W\cup B.
\end{equation*}
For a positive integer \(\ell\) satisfying
\begin{equation}\label{eq:ell-range}
 H\ge4(\ell+1),
\end{equation}
put
\begin{equation}\label{eq:deletion-definition}
 Q_\ell=
 \bigcup_{j=1}^{\ell}\ \bigcup_{c=2jH}^{(2j+1)H-2}\Cos_{-vc},
 \qquad T_\ell=T_0\setminus Q_\ell,
 \qquad C_\ell=C(T_\ell).
\end{equation}
Write \(C_0=C(T_0)\). For both parities, the choice of \(W\) keeps
\(-vi\) out of \(T_0\) for \(0\le i\le H-2\). These exponents account for
the first row of zeros of \(C_\ell^\perp\).

\Needspace{9\baselineskip}
\subsection{Distance bounds for the nested family}
For completeness, we prove the coset intersection criterion and the
basic distance bounds. The proof of Theorem~\ref{thm:deletion} identifies
the rectangle of zeros used in Proposition~\ref{growing}.

\Needspace{8\baselineskip}
\begin{lemma}[{\cite[Lemma~3.15]{Song}}]\label{lem:collision}
Let \(j\ge1\) and \(4(j+1)\le H\). For
\(1\le b\le2^{h+1}-2\) and \(2jH\le c\le(2j+1)H-2\), we have
\(\Cos_b=\Cos_{-c}\) if and only if
\[
 (b,c)\in\left\{
 \begin{aligned}
 &(2^{h+1}-2j-1,\,(2j+1)H-2),\\
 &(2^{h+1}-4j-1,\,2jH+H/2-1)
 \end{aligned}\right\}.
\]
\end{lemma}
\begin{proof}
Write \(n-c=aH+q\), where \(a=2^h-1-2j\) and \(1\le q<H\).
In the \(m\)-bit word for \(n-c\), the first \(h\) bits represent \(a\)
and the last \(s\) bits represent \(q\), with the most significant bit
first. Since \(2j\le 2^{s-1}-2\), the word for \(a\) begins and ends
with a one and, if \(h=s+1\), begins with two ones. Its longest zero
run has length at most \(s-2\).

A rotation representing \(b<2^{h+1}\) must begin with \(s-1\) zeros.
All these zeros must occur in the word for \(q\). As \(q\ne0\), this
leaves just two choices. If \(q=1\), the rotation gives \(b=2^h+a\).
If \(q=H/2\), it gives \(b=2a+1\). Substituting
\(c=(2j+1)H-1-q\) yields the two pairs, both in the stated ranges.
\end{proof}

\Needspace{9\baselineskip}
\begin{theorem}[{\cite[Theorem~3.16]{Song}}]\label{thm:deletion}
Under~\eqref{eq:ell-range}, the codes in~\eqref{eq:deletion-definition}
satisfy
\begin{align}
 k_\ell:=\dim C_\ell
   &=n-|T_0|+|T_0\cap Q_\ell|,\label{eq:deletion-dim}\\
 d(C_\ell)&\ge2^{h+1}-4\ell-1,\label{eq:deletion-primal}\\
 d(C_\ell^\perp)&\ge H+2\left\lceil\frac{\ell}{2}\right\rceil.
 \label{eq:deletion-dual}
\end{align}
For fixed \(\ell\), \(k_\ell/n\to1/2\) as \(m\to\infty\).
For fixed \(m\), these codes form a strictly increasing chain
\begin{equation}\label{eq:strict-chain}
 C_0\subsetneq C_1\subsetneq\cdots\subsetneq C_\ell.
\end{equation}
\end{theorem}
\begin{proof}
The integer \(v\) is a unit modulo \(n\). Indeed, for odd \(m\),
\((2H-1)(2H+1)=2n+1\). By Lemma~\ref{lem:collision}, for each
\(1\le j\le\ell\) the smallest \(b\in[1,2^{h+1}-2]\) affected by row \(j\)
is \(2^{h+1}-4j-1\). These minima strictly decrease with \(j\), so
\[
 v(2^{h+1}-4j-1)\in T_{j-1}\setminus T_j,\qquad
 \{vb:1\le b\le2^{h+1}-4\ell-2\}\subseteq T_\ell.
\]
The first assertion proves~\eqref{eq:strict-chain}. The BCH bound
applied to the second proves~\eqref{eq:deletion-primal}.

We verify that \(-vi\notin T_0\) for \(0\le i\le H-2\).
The case \(i=0\) follows from the definition of \(T_0\). For \(i>0\),
\(\wt(i)\le s-1\). If \(m=2s\), then \(\wt(-i)\ge s+1\) and
\(T_0\subseteq E_{\le s}\). If \(m=2s+1\), then
\[
 vi=(i-1)2H+(2H-i),\qquad 2H-i=(2H-1)-(i-1).
\]
The two blocks of \(s+1\) bits are complementary, so \(\wt(-vi)=s\)
and \(-vi\notin W\). Moreover, for \(1\le b\le4H-2\),
\(\wt(b)\le s+1<s+2\le\wt(-i)\). Hence \(-vi\notin B\).

This accounts for the row \(j=0\). The other rows follow from the
definition of \(Q_\ell\), so
\begin{equation}\label{eq:del-rectangle}
 \{v(i+2jH):0\le i\le H-2,\ 0\le j\le\ell\}
 \subseteq T(C_\ell^\perp).
\end{equation}
Lemma~\ref{box} gives \(d(C_\ell^\perp)\ge H+\ell\).
Since \(0\notin T_\ell\), every word of \(C_\ell^\perp\) has even
weight. Taking the least even integer at least \(H+\ell\) gives~\eqref{eq:deletion-dual}.

Finally, \(|T_\ell|=|T_0|-|T_0\cap Q_\ell|\) gives~\eqref{eq:deletion-dim}.
By symmetry of the binomial coefficients,
\[
 |W|=
 \begin{cases}
  2^{m-1}-1 &\text{if \(m\) is odd},\\
  2^{m-1}-1-\frac12\binom ms &\text{if \(m\) is even}.
 \end{cases}
\]
Thus \(\dim C_0/n\to1/2\), since \(\binom ms=O(2^m/\sqrt m)\) and
\(|B|\le m(2^{h+1}-2)=o(n)\). For fixed \(\ell\),
\(0\le k_\ell-\dim C_0\le m\ell(H-1)=o(n)\).
\end{proof}

For even \(m\), the stronger bound \(d(C_\ell^\perp)\ge3H/2\)
was obtained in~\cite[Theorem~3.16]{Song}. Our estimates below do
not require this bound. We use the binary weights of the exponents for
the upper bound and the full rectangle in~\eqref{eq:del-rectangle} for
the lower bound.

\Needspace{12\baselineskip}
\subsection{A fixed number of deleted rows}
We use \(\wt(a+b)\le\wt(a)+\wt(b)\), since two copies of a power of two can be replaced
by one copy of the next power, with indices taken modulo \(m\). The all-one representation
of zero, if obtained, is replaced by zero.

\Needspace{5\baselineskip}
\begin{prop}\label{fixed}
Assume~\eqref{eq:ell-range}. Put \(w_\ell=\max_{1\le j\le\ell}\wt(j)\). Then
\[
 E_{\le s-1-w_\ell}\subseteq T_\ell\subseteq E_{\le s+2},
 \qquad R(C_\ell)<2^{4+w_\ell}.
\]
In particular \(R(C_\ell)\) is bounded for fixed \(\ell\).
\end{prop}
\begin{proof}
Write \(c=2jH+i\) with \(1\le j\le\ell\) and \(0\le i\le H-2\) in~\eqref{eq:deletion-definition}.
Here \(1\le w_\ell\le s-2\). For even \(m\), each \(1\le b\le 2H-2\) has weight at most \(s\),
while \(\wt(-2jH-i)\ge 2s-\wt(j)-(s-1)\). This proves both inclusions when \(m\) is even.

For odd \(m\), \(n=2H^2-1\). For \(1\le b\le H\) the two blocks in
\[
 vb=(b-1)2H+(2H-b)
\]
are complementary in \(s+1\) bits, so \(\wt(vb)=s+1\). For \(b=H+1+u\) with \(0\le u<H\),
\(vb\equiv 2Hu+(H-u)\). Its weight is at most \(s+1\), since for \(u>0\), \(\wt(H-u)=s-\wt(u-1)\).
For \(b=2H+i\) with \(1\le i\le2H-2\), \(vb\equiv v(i-1)+1\), of weight at most \(s+2\).
This proves the upper inclusion.

Finally \(-v(2jH+i)\equiv v(j-i)-j\). If \(i\ne j\), then \(0<|i-j|\le H\), so \(\wt(v(j-i))\ge s\)
by the first case and complementation. Subadditivity gives \(\wt(v(j-i)-j)\ge s-w_\ell\).
For \(i=j\) the weight is \(m-\wt(j)\). Thus none of the layers up to \(s-1-w_\ell\)
is removed. Lemma~\ref{rm} gives
\[
 R(C_\ell)\le \frac{(2^{s+3}-1)2^{m-s+1+w_\ell}}{2^m-1}<2^{4+w_\ell}.
\]
\end{proof}

\Needspace{10\baselineskip}
\subsection{A growing number of deleted rows}\label{sec:growing}
The first row in~\eqref{eq:del-rectangle} is already present before any
deletion. We now use the other \(\ell\) rows to obtain a quadratic bound.
\Needspace{5\baselineskip}
\begin{prop}\label{growing}
For \(m\ge7\) and \(1\le\ell\le H/4-1\),
\[
 d(C_\ell^\perp)\ge\max\left\{H+2\left\lceil\ell/2\right\rceil,M(\ell)\right\}.
\]
If \(\sqrt H=o(\ell)\) and \(m\ell=o(H)\), then
\[
 \frac{\dim C_\ell}{n}\to\frac12,\qquad
 R(C_\ell)\ge\frac{(2^{h+1}-4\ell-1)M(\ell)}{2^m-1}
 \sim\frac{\ell^2}{4H}\longrightarrow\infty.
\]
\end{prop}
\begin{proof}
Apply Theorem~\ref{grid} to~\eqref{eq:del-rectangle} with \(q=2H\) and \(b=0\).
Combine the resulting bound with Theorem~\ref{thm:deletion}. Since
\(\dim C_0/n\to1/2\), the rate follows from
\[
 0\le\dim C_\ell-\dim C_0=|T_0\cap Q_\ell|\le m\ell(H-1)=o(n).
\]
Finally \(M(\ell)\sim\ell^2/8\), \(4\ell=o(2^h)\) and \(2^m=2^hH\). Substitution
in~\eqref{eq:deletion-primal} gives the product bound.
\end{proof}

For example, taking \(\ell=\lfloor H/m^2\rfloor\) gives a lower bound
asymptotic to \(H/(4m^4)\). In the full range of Proposition~\ref{growing},
\(4\ell+1=o(H)\) and \(M(\ell)/H\to\infty\). As \(2^{h+1}\ge2H>\sqrt2\,H>\sqrt n\),
both distances exceed \(\sqrt n\) for all sufficiently large \(m\).

\Needspace{10\baselineskip}
\section{Cyclic Plotkin sums of rate one half}\label{sec:plotkin}

At odd length the rate cannot equal \(1/2\). Doubling the length
allows us to attain this rate. Wang et al.~\cite{WangSong} and
He~\cite{He} studied self-dual cyclic codes of even length. We use
nested cyclic codes of complementary dimensions to control the
distance product without imposing self-duality.

For binary cyclic codes \(B\subseteq A\) of the same odd length \(n\), let
\[
 \cP(A,B)=\{(u,u+v):u\in A,\ v\in B\}.
\]
The generalized van Lint theorem of Chen and Ding~\cite[Theorem~1]{ChenDing}
gives a cyclic code equivalent to this Plotkin sum
(see also Xu and Fang~\cite[Lemma~2]{XF}). Explicitly, the position indexed by \(i\)
is taken from coordinate \(i\bmod n\) in the first half if \(i\) is even and in the second
half if \(i\) is odd. This is a permutation since \(n\) is odd. A cyclic shift shifts both
blocks and exchanges them. The exchange preserves the code because \(u+v\in A\).

For \(v\ne0\), \(\wt(u)+\wt(u+v)\ge\wt(v)\), with equality at \(u=0\). For \(v=0\), the
weight is \(2\wt(u)\). Before the permutation, \((x,y)\) is in the dual exactly when \(x+y\in A^\perp\)
and \(y\in B^\perp\). Thus, writing \(\cP=\cP(A,B)\), we have
\begin{equation}\label{plotkin}
 \begin{aligned}
 \dim\cP&=\dim A+\dim B,\\
 d(\cP)&=\min\{2d(A),d(B)\},\\
 d(\cP^\perp)&=\min\{2d(B^\perp),d(A^\perp)\}.
 \end{aligned}
\end{equation}
In particular, \(R(\cP)\le\min\{R(A),R(B)\}\). We therefore need two nested codes with
large products. The ordering in Section~\ref{sec:grid} supplies both.
\Needspace{5\baselineskip}
\begin{corollary}\label{plot-main}
Let \(m\ge32\), \(N=2(2^m\pm1)\), and let \(J,\ell\) be as in
Theorem~\ref{plus}. There exists a binary cyclic code \(\cP\) of
length \(N\) and dimension \(N/2\) with
\[
 R(\cP)\ge\frac{JM(\ell)}{N}
 =\Theta\left(\frac{\sqrt N}{(\log_2N)^2}\right).
\]
\end{corollary}
\begin{proof}
Use \(J,\ell\) and the coset ordering from Section~\ref{sec:grid}, with
\(n=N/2\). For each type \(e\), take the first \(\lfloor c_e/2\rfloor\)
cosets for \(T(A)\) and the first \(\lceil c_e/2\rceil\) for \(T(B)\). Include zero only
in \(T(B)\). Then
\[
 T(A)\subseteq T(B),\qquad |T(A)|+|T(B)|=1+\sum_e r_ec_e=n.
\]
Thus \(B\subseteq A\) and \(\dim A+\dim B=n\). Both codes satisfy~\eqref{pair}. Substitution
in~\eqref{plotkin} gives \(d(\cP)\ge J\) and \(d(\cP^\perp)\ge M(\ell)\).
\end{proof}
For \(n=2^m+1\), the distinction between rate \(1/2\) and self-duality is essential. Every
irreducible factor of \(X^n-1\) is self-reciprocal. At length \(2n\), duality replaces
its multiplicity \(e\) by \(2-e\). The only self-dual cyclic code therefore has generator
\(X^n-1\) and distance two.

\Needspace{12\baselineskip}
\section{Blocks with fixed end bits at length \texorpdfstring{\(2^m-1\)}{2 to the power m minus 1}}\label{sec:blocks}

The block construction in~\cite[Section~3.1]{Song} partitions the
\(m\) bits into equal blocks, each containing at least one zero. Here we
fix both end bits of each variable block and allow a short remainder.
This removes the divisibility condition on the block length. We then
choose \(N_e/e\) cosets of each size \(e\) as in~\eqref{range:quota},
pairing opposite cosets whenever possible. The product bound grows more
slowly than that of Theorem~\ref{plus}, but this choice also determines
the hull dimension.

\subsection{The construction and its hull}

Each variable block starts with zero and ends with one. Thus no run crosses
the boundary between two adjacent variable blocks.
For \(m\ge16\) and \(n=2^m-1\), choose an integer \(x\) such that
\[
 \lceil\log_2 m\rceil+3\le x\le\lfloor(m-1)/2\rfloor.
\]
This interval is nonempty for \(m\ge16\). Put
\begin{equation}\label{range:par}
 Q=2^{x-2},\quad S=\left\lfloor\frac{m-1}{x}\right\rfloor-1,\quad
 r=m-(S+1)x-1,\quad L=2^{m-x+1}.
\end{equation}
Thus \(S\ge1\) and \(0\le r<x\). Here \(x\) is the block length and \(Q\) counts the possible
interiors before the two constant interiors are removed.

\Needspace{5\baselineskip}
\begin{theorem}\label{range:main}
Let \(m\ge16\), \(n=2^m-1\) and
\(\lceil\log_2m\rceil+3\le x\le\lfloor(m-1)/2\rfloor\).
There exists a binary cyclic code \(C\) of length \(n\) and dimension
\((n-1)/2\) with the following properties. With \(S,Q,L\) as
in~\eqref{range:par}, put
\begin{equation}\label{range:bounds}
 D=S(Q-3)+2,\qquad E=2L=2^{m-x+2}.
\end{equation}
Then
\[
 \begin{array}{c|ccc}
    & d(C) & d(C^\perp) &\dim\Hull(C)\\ \hline
  m\ \text{even} & \ge D & \ge E & 0\\
  m\ \text{odd} & \ge E & \ge D & \displaystyle\prod_{p\mid m}(p+1)-1
 \end{array}
\]
where \(\Hull(C)=C\cap C^\perp\) and \(p\) runs over the distinct primes dividing \(m\).
For \(x=\lceil\log_2 m\rceil+3\),
\begin{equation}\label{range:growth}
 \frac{d(C)d(C^\perp)}n\ge\frac{DE}{n}
 =\frac{2^m}{2^m-1}\left[S\left(1-\frac3Q\right)+\frac2Q\right]
 \sim\frac{m}{\log_2m}.
\end{equation}
\end{theorem}

\Needspace{8\baselineskip}
\subsection{Selecting the defining set}
Read each word from its least significant bit to its most significant bit. Powers of symbols
denote repetitions, and juxtaposition denotes concatenation. Let \(A_i\) be the \(x-2\)
bits of \(a_i\), including leading zeros, read in the same order. Let \(B\) consist of
the integers represented by
\begin{equation}\label{range:word}
 \big(0^{x-2}\,111\big)\,\big(0^{\lfloor r/2\rfloor}1^{\lceil r/2\rceil}\big)\,
 (0\,A_0\,1)(0\,A_1\,1)\cdots(0\,A_{S-1}\,1)
\end{equation}
with \(1\le a_i\le Q-2\) for \(0\le i<S\). Write
\[
 T_*=\bigcup_{a\in B}(\Cos_a\cup \Cos_{-a}).
\]
We will construct \(F=C(T)\) with \(T_*\subseteq T\). We take \(C=F\) for even \(m\) and \(C=F^\perp\) for odd \(m\).

\begin{proof}[Proof of Theorem~\ref{range:main}]
Call a nonconstant word admissible if each cyclic run of identical bits has length at most
\(x-2\). Admissibility is preserved under rotations and complementation. Its top \(x-1\)
bits include both symbols, so the integer represented by any admissible word belongs to
\([L,n-L]\).

\smallskip\noindent\emph{The prescribed cosets have size \(m\).}\enspace
In each block \(0A_i1\), the interior contains both symbols, so every run has length at
most \(x-2\). The two bits across consecutive blocks are \(10\). If \(r=0\), there is no
padding. If \(r=1\), the three ones following the initial zeros become four ones. If \(r\ge2\),
the padding starts with zero and ends with one, and each of its runs has length at most
\(\lceil r/2\rceil\le x-2\). Thus all prescribed words are admissible.

Cut the circular word at each occurrence of \(10\), immediately after the one. The first
piece \(0^{x-2}111\), with an extra one if \(r=1\), is the unique piece longer than \(x\).
All other pieces lie within one block or the padding. A rotation fixing the word must
fix the start of this unique piece. The least period is therefore \(m\). Hence
\[
 |T_*|\le 2m(Q-2)^S <2m\,2^{m-x-1-2S}\le 2^{m-5},
\]
where \(2^x\ge8m\) and \(S\ge1\).

\smallskip\noindent\emph{The number of cosets to select.}\enspace
For \(e\mid m\), we select \(N_e/e\) cosets of size \(e\), where \(N_e\)
is the count in~\eqref{range:quota}. In particular \(N_e\le2^{e-1}\), with
\(N_e=0\) if \(m/e\) is even, and
\[
 N_m\ge2^{m-1}-2^{\lfloor m/2\rfloor+1}>|T_*|.
\]

\smallskip\noindent\emph{The available cosets.}\enspace
For \(e>1\), consider words of least period \(e\) and repeat them \(m/e\) times. If \(e<x\),
every such word is admissible. For \(e\ge x\), each nonconstant inadmissible word contains
\(01^{x-1}\) or \(10^{x-1}\) on the circle. There are at most \(2e\,2^{e-x}\le2^{e-2}\)
such words. If a rotation of a word of least period \(e\) is its complement, twice the
shift is a period. Hence \(e\) is even and its two halves are complementary. There are
at most \(2^{\lfloor e/2\rfloor}\) such words. Since \(e\ge x\ge7\), more than
\[
 2^e-2^{e-2}-3\cdot2^{\lfloor e/2\rfloor}>2^{e-1}
\]
admissible words of least period \(e\) belong to pairs of distinct cosets \(\Cos_a,\Cos_{-a}\).

\smallskip\noindent\emph{Selecting \(T\).}\enspace
For every \(e>1\) dividing \(m\), we select \(N_e/e\) admissible cosets of size \(e\),
starting with all of \(T_*\) when \(e=m\). Order the remaining pairs by their smaller coset
leaders.

Suppose first that \(m\) is even. For \(e<x\), take the odd-weight cosets themselves. They
are closed under negation, since complementing \(m\) bits preserves weight parity. For
\(e\ge x\) with \(N_e>0\), \(m/e\) is odd and \(e=2u\) is even. If the remaining number
of cosets is odd, first select one coset fixed by negation. To obtain it, let \(v\) be
the length-\(u\) prefix of \(00101010\ldots\) and repeat \(v\bar v\) to length \(m\), where
the bar denotes complementation. If \(u\) is even, \(v\bar v\) has a unique cyclic zero
run of length two. If \(u\) is odd, it has a unique cyclic zero run of length three. All
runs have length at most three. Thus the least period is \(e\), and a shift by \(u\) complements
the word. This coset is outside \(T_*\), since the prescribed words and their complements
have a run of length \(x-2\ge5\). Fill the remaining places with pairs. At most \(N_e\)
words in pairs are needed in total, including those already in \(T_*\). This gives \(-T=T\).

Suppose now that \(m\) is odd. No nonconstant coset is fixed by negation. For each \(e\),
select pairs and, if \(N_e/e\) is odd, one coset from one more pair, using its smaller
leader. For \(e<x\) all cosets of this size are available, and for \(e\ge x\) the preceding
count suffices. In both cases \(0\notin T\). By~\eqref{range:quota},
\[
 \dim C=\begin{cases} n-|T| & \text{if \(m\) is even},\\
 |T| & \text{if \(m\) is odd}\end{cases}
 =2^{m-1}-1 .
\]

\smallskip\noindent\emph{The two distances.}\enspace
Since \(T\subseteq[L,n-L]\), the defining set \(\Z_n\setminus(-T)\) of \(F^\perp\) contains
\(-L+1,\ldots,L-1\). The BCH bound gives \(d(F^\perp)\ge 2L\).

Let \(b\) be the integer in~\eqref{range:word} with all \(a_i=1\). The first interior starts
at bit \(m-Sx+1\), with bit positions numbered from zero. Thus
\[
 B=\left\{b+\sum_{i=0}^{S-1}u_i c_i:0\le u_i\le Q-3\right\},
 \quad c_i=2^{m-Sx+1+ix}.
\]
Since \(\gcd(c_i,n)=1\), Lemma~\ref{box} gives \(d(F)\ge D\).

\smallskip\noindent\emph{The hull.}\enspace
As \(\Hull(F)=\Hull(F^\perp)\), formula~\eqref{dual} gives
\[
 \dim\Hull(C)=n-\big|T\cup(\Z_n\setminus(-T))\big|=|T\setminus(-T)|.
\]
For even \(m\) this is zero. For odd \(m\), precisely one unpaired coset of size \(e\)
occurs when \(N_e/e\) is odd. For \(e>1\) dividing \(m\), the number of odd-weight words
of least period \(e\) equals half the number of words of least period \(e\), since complementation
reverses parity. By M\"obius inversion,
\[
 N_e=\sum_{d\mid e}\mu(e/d)2^{d-1},\qquad
 \frac{N_e}{e}\equiv N_e\equiv\mu(e)\pmod2 .
\]
Only the term \(d=1\) contributes modulo two. The hull dimension is therefore
\[
 \sum_{\substack{e\mid m,\ e>1\\e\ \mathrm{squarefree}}}e
 =\prod_{p\mid m}(p+1)-1.
\]
Finally, \(E=2^m/Q\) gives the identity in~\eqref{range:growth}. With the smallest allowed
\(x\), \(S\sim m/\log_2m\) and \(Q\to\infty\), which proves the asymptotic formula.
\end{proof}

\Needspace{10\baselineskip}
\subsection{Minimum hull dimension and choice of block length}
\begin{corollary}\label{range:minhull}
If \(m=p^a\ge16\) for an odd prime \(p\) and \(a\ge1\), the smallest hull dimension of
a binary cyclic code of length \(2^m-1\) and dimension \(2^{m-1}-1\) is \(p\).
\end{corollary}
\begin{proof}
The defining set of any such code has size \(2^{m-1}\). Every nonzero coset has size divisible
by \(p\), so the defining set contains \(0\). The number of remaining elements is odd.
Negation pairs the nonzero cosets without fixed cosets, hence at least one coset is unpaired.
It contributes at least \(p\) to the hull dimension. Theorem~\ref{range:main} attains this
bound.
\end{proof}

\Needspace{5\baselineskip}
\begin{example}
Take \(m=1024\) and \(x=13\). Then \(Q=2048\), \(S=77\), and \(r=9\). The code is LCD and satisfies
\[
 n=2^{1024}-1,\quad k=2^{1023}-1,\quad
 d(C)\ge157467,\quad d(C^\perp)\ge2^{1013}.
\]
In particular, \(d(C)d(C^\perp)/n>157467/2048>76.88\).
\end{example}

\smallskip\noindent\emph{Choice of the block length.}\enspace
More generally, if \(x=o(m)\) in the permitted range, then \(S\sim m/x\) and \(DE/n\sim m/x\).
For instance, \(x=\lceil\sqrt m\rceil\) for sufficiently large \(m\) gives \(DE/n\sim\sqrt m\)
and \(D\sim\sqrt m\,2^{\lceil\sqrt m\rceil-2}\). Thus one can increase the smaller distance
bound at the cost of slower growth of the product bound.

\Needspace{9\baselineskip}
\section{Concluding remarks}\label{sec:conclusion}

Theorems~\ref{plus} and~\ref{rec-main} give two estimates for \(R(C)\)
at length \(2^m+1\). The first applies to every \(m\ge32\), with
\(|k-(n-1)/2|\le m\). The second gives \(k=(n-1)/2\) and
\(R(C)=n^{1-o(1)}\) along a sequence of odd exponents. At length
\(2^m-1\), the interpolation and block constructions both attain
dimension \((n-1)/2\). The former gives the larger asymptotic bound
on \(R(C)\), while the latter determines the hull dimension.

\Needspace{27\baselineskip}
\begingroup
\linespread{1.00}
\endgroup
\end{document}